\documentclass[fleqn,usenatbib]{mnras}

\usepackage{newtxtext,newtxmath}

\usepackage[T1]{fontenc}

\DeclareRobustCommand{\VAN}[3]{#2}
\let\VANthebibliography\thebibliography
\def\thebibliography{\DeclareRobustCommand{\VAN}[3]{##3}\VANthebibliography}

\usepackage{graphicx}	
\usepackage{amsmath}	

\usepackage{xspace}
\usepackage{color,soul}
\definecolor{lightblue}{rgb}{.70,.95,1}
\definecolor{lightpurple}{rgb}{.88,.80,1}

\newcommand{\clump}{{\color{black} Detritus}\xspace}

\title[N-rich debris in \textit{Gaia} DR4]{A recently disrupted globular cluster in the inner Galaxy revealed by an overdensity of nitrogen-rich stars in Gaia DR4}

\author[S. Kane et al.]{Sarah G. Kane,$^{1}$\thanks{Co-first authors. Both authors contributed equally to this work.}\thanks{E-mail: sgk27@cam.ac.uk}
Anke Ardern-Arentsen,$^{2}$$^{\star}$
HanYuan Zhang,$^{3}$ Adam M. Dillamore,$^{2}$
Alexander P. Ji,$^{4,5,6}$
\newauthor
Vedant Chandra,$^{7}$ Andrew R. Casey,$^{8,9}$
Hillary Andales,$^{4,5}$ Madeleine McKenzie,$^{10}$ Stephanie Monty,$^{11}$
\newauthor
Vasily Belokurov$^{1}$
\\
$^{1}$ Institute of Astronomy, University of Cambridge, Madingley Road, Cambridge CB3 0HA, UK \\
$^{2}$ School of Mathematics and Physics, University of Surrey, Guildford GU2 7XH, UK \\
$^{3}$ Max-Planck-Institut f\"ur Astronomie, K\"onigstuhl 17, D-69117 Heidelberg, Germany \\
$^{4}$ Kavli Institute for Cosmological Physics, University of Chicago, 5640 S. Ellis Avenue, Chicago, IL 60637, USA \\
$^{5}$ Department of Astronomy \& Astrophysics, University of Chicago, 5640 S. Ellis Avenue, Chicago, IL 60637, USA \\
$^{6}$ NSF-Simons AI Institute for the Sky (SkAI), 172 E. Chestnut Street, Chicago, IL 60611, USA \\
$^{7}$ MIT Kavli Institute for Astrophysics and Space Research, 70 Vassar St, Cambridge, MA 02139, USA \\
$^{8}$ Center for Computational Astrophysics, Flatiron Institute, 162 5th Ave, New York, NY 10010, USA \\
$^{9}$ School of Physics and Astronomy, Monash University, VIC 3800, Australia \\
$^{10}$ Observatories of the Carnegie Institution for Science, 813 Santa Barbara St., Pasadena, CA 91101, USA \\
$^{11}$ Department of Astronomy, New Mexico State University, Las Cruces, NM 88003, USA
}

\date{Accepted XXX. Received YYY; in original form ZZZ}

\pubyear{\the\year{}}

\begin{document}
\label{firstpage}
\pagerange{\pageref{firstpage}--\pageref{lastpage}}
\maketitle

\begin{abstract}
We present the discovery of a new substructure in the inner Galaxy found in Gaia DR4, characterized by a significant overdensity in energy ($E$) and angular momentum ($L_z$) of 32 nitrogen-enhanced field stars. 
They have a median $\mathrm{[M/H]}\approx-1.33$ and a narrow metallicity range, with an inter-quartile range of $0.2$~dex that is dominated by measurement uncertainty. The substructure spans only a small range in integrals of motion, including $E$, $L_z$, and actions, yet is spread across a broad swath of the sky. 
Based on the chemistry, dynamics and spatial distribution, we suggest that this is the debris of a recently ($\lesssim2$~Gyr) dissolved GC, which we name \emph{\clump}. Its $E$--$L_z$ distribution is elongated roughly along a line of constant Jacobi energy, as expected if the Galactic bar is dispersing the debris. 
\clump marks the first detection of disrupted GC material that is neither a thin stream nor associated with an existing GC, yet maintains similar integrals of motion and some spatial coherence, prior to complete phase mixing. \clump therefore represents an intermediate stage in cluster dissolution, a crucial step in characterizing the role of GCs in building the Milky Way's stellar halo.
\end{abstract}



\section{Introduction}
\label{sec:intro}

Globular clusters (GCs), massive, generally ancient groups of thousands to millions of stars, are numerous in the halo of the Milky Way \citep[MW; see catalogs in][]{Harris_2010, vasiliev_gc} and also in the halos of other nearby galaxies \citep{Brodie_Strader_2006}. The ubiquity of GCs suggests their intrinsic connection to galaxy formation, and because they form their many stars with such great efficiency, they have been hypothesized to be the early building blocks of the Galaxy's stellar halo \citep{Martell_2010, Martell_2011}. Observations with JWST of dense, clumpy star-forming regions in lensed galaxies at high redshift \citep[$z\approx6-10$;][]{Adamo_2024, mowla_firefly_sparkle} have begun to offer exciting evidence that this may also be the case in other early galaxies.

Although the MW still hosts over 150 intact GCs, its stellar halo is expected to be a graveyard of dissolved GCs that have not survived to the present day. Internal and external processes including two-body relaxation, tidal stripping, and disk and bulge shocking, are thought to have dissolved smaller clusters entirely, and even the most initially massive clusters have likely lost many of their stars \citep{Gnedin_Ostriker_1997, Baumgardt_2001, Baumgardt_Makino_2003}. This prediction is evidenced by the repeated observation of extremely nitrogen-enhanced stars in the MW halo \citep{Martell_2010, Martell_2011, Martell_2016, Schiavon_2017, Horta_nrich_stars, belokurov_kravstov_nitrogen}, which are usually attributed to formation in the second population of a GC.

The label of second population (2P) describes GC members characterized by anomalous light element abundances, particularly nitrogen (N), sodium, and aluminum enhancement and oxygen and magnesium depletion. By contrast, first population (1P) members are chemically consistent with field stars that formed in the host galaxy at similar metallicities \citep{Gratton_2004, Carretta_2009a, Carretta_2009b, Milone_2017}. Together, the 1P and 2P form the multiple stellar populations phenomenon, a characteristic so distinctive to and ubiquitous across sufficiently massive GCs \citep{Milone_2020, Lagioia_2024} that it is often thought of as a defining feature of this class of object \citep[][]{Bastian_multiple_pops_in_GC, Gratton_what_is_GC, milone_multiple_pops_GCs}. It is the unique chemical signature of 2P stars that enables them to be identified as originating from a GC after escaping into the field, particularly via high N overabundance \citep{Martell_2016, Schiavon_2017, belokurov_kravstov_nitrogen}. Although these stars are rare, constituting only $\sim2-3\%$ of the inner halo and less further out \citep{Horta_nrich_stars}, they remain our best tracers of the Galaxy's dissolved GCs.

Although some GC debris is observable as a spatially coherent stellar stream \citep[e.g.][]{Belokurov_2006, Ibata_2021, Bonaca_streams_gaia} or in tidal tails \citep{Palau_2021}, it will slowly phase-mix and become indistinguishable from the surrounding field on the sky \citep{Helmi_White_1999}. This process happens much faster at the inner Galaxy, where orbits are shorter. In principle, such debris should still remain clustered in integrals of motion (IoM), such as energy, angular momentum, and actions, given that these are conserved properties. In practice, however, this coherence will erode in the inner Galaxy, where most N-rich stars are located, as the effects of the Galactic bar and dynamical friction will be most pronounced there \citep{Woudenberg_2025_bar, Dillamore_2025_bar, Kane_2026_GC_clustering} and thus will change orbits over long timescales. As a result, although studies have linked individual N-rich field stars to surviving birth clusters \citep{Savino_Posti_2019, Hanke2020_method, Xu2024_method, Souza2024_terzan5_runaway}, associations between N-rich stars and the intact GCs are weak at the population level \citep{Kane_2026_GC_clustering}. Only a rare few GCs have been discovered in the intermediate stages of disruption between a stellar stream and complete phase mixing, such as ED-2 \citep{Dodd_2023, Dodd_2025}. However, these objects are essential for characterizing GC disruption, a crucial process in the formation of the Galactic stellar halo.

In this Letter, we report the discovery of a GC in an intermediate stage of dissolution using the recently released \textit{Gaia} DR4. Among the treasure trove of data products provided by the \textit{Gaia} mission \citep{gaia_mission} are the low resolution ($R\approx60$) BP/RP  \citep[XP][]{gaia_bprp_processing, Gaia_bprp_calibration, DR4_BPRP_Calibration_Montegriffo_2026} spectra. Their wide wavelength coverage captures the CN molecular features at $388$~nm and 421.5~nm as well as NH at $\sim336$~nm. 
Analysis of the \textit{Gaia} DR3 XP spectra has shown that they are sensitive to nitrogen abundances in general \citep{fallows_sanders_bprp} and to the extreme nitrogen enhancement of 2P stars in particular \citep{Mehta_2025, Kane_2024}. Using the nitrogen to total metallicity ratio ([N/M]) inferred from DR4 XP spectra \citep{ji_dr4_catalog}, we identify a new group of dynamically coherent N-rich giants in the inner Galaxy. We suggest that this is the debris of a GC that was disrupted recently enough that its escapees maintain similar integrals of motion.

\section{Data}
\label{sec:data}

The foundation of this work is the recently released \textit{Gaia} DR4 and associated value-added catalogs developed by the community in the days since its release.

All stellar parameters and abundances used in this work ($T_\mathrm{eff}$, $\log g$, [M/H], [$\alpha$/M] [N/M], and [C/M]) are adopted from the catalog in \citet[][see also Ji et al. in prep]{ji_dr4_catalog}. In short, this work predicts stellar parameters and abundances from the low resolution \textit{Gaia} BP/RP spectra using \texttt{XGBoost} \citep{xgboost}, following from the work of \citet{andrae_2023} using the \textit{Gaia} DR3 BP/RP spectra. The original \citet{andrae_2023} catalog included only $T_\mathrm{eff}$, $\log g$ and [M/H], but the efficacy of predicting bulk $\alpha$-element, C, and N abundances from the BP/RP spectra has since been demonstrated many times over \citep[see e.g.,][]{li_alpha_bprp, Hattori_2024, Ardern-Arentsen_2025, fallows_sanders_bprp}. The C and N information in \citet{ji_dr4_catalog} come from the APOGEE DR19 \citep{Kollmeier2026,SDSSDR19} ASPCAP \citep{aspcap,Meszaros2025} training sample. The APOGEE data includes many N-rich stars, in GCs and the field. 

We used the updated v0.6A of this catalog in our work (the final version, which will be published), which includes $299\,857\,172$ sources. Note that the \citet{ji_dr4_catalog} already includes quality cuts based on the \texttt{step-1} parameters that determine which stars have reported [N/M] in \texttt{step-2}, but we implement our own cuts in stellar parameters for reliable abundances, approximately in accordance with \citet{Kane_2024}.
To select giants, we impose a cut for $\log g<3.5$ and $T_\mathrm{eff}<5200$ in the \texttt{step-1} stellar parameters. In alignment with the performance of the [N/M] prediction performance of the \citet{ji_dr4_catalog} model, we also restrict our sample to giants with surface gravities $\log g \geq 2$, here using the \texttt{step-2} stellar parameters. We also remove stars with $\mathrm{[M/H]}<-1.8$, as the CN features grow weaker in this regime. In accordance with the suggested use of the catalog, we use only stars with the flag $\texttt{c\_star\_clean}=1$, those which have WISE and 2MASS photometry reported, and \texttt{ebvm2\_d0}$\,<0.3$, which includes a combination of 3-dimensional dust maps (see \citealt{ji_dr4_catalog} for details). 
Variable stars are also removed. 
Only stars with both [M/H] and [N/M] reported are used in this work. We remove stars with $\mid b \mid < 10^\circ$ as well as stars near the LMC and SMC. Unless where relevant, known GC members identified in \citet{vasiliev_gc} are excluded from our analysis.

Orbital properties are adopted from the value-added catalog described in Price-Whelan et al. (in prep.)\footnote{\url{https://users.flatironinstitute.org/~gaia/dr4/value_added_catalogs/GaiaSourceWithRv_actions_Price-Whelan/README.md}}. All astrometry and radial velocities are adopted from \textit{Gaia} DR4, and distances are taken as the inverse of the parallax corrected by the \texttt{tentative\_parallax\_bias}. To ensure good distance estimates, only stars with parallax/error $>5$ are kept. We keep good astrometric solutions indicated by $\texttt{RUWE}<1.4$. The Solar position and velocity in this value-added catalog are $(-8.275, 0, 0.0208)$~kpc and $v_\odot=(8.4, 251.8, 8.4)$~km/s, respectively, and all dynamics are calculated using \texttt{Gala} \citep{PriceWhelan2017} in the \texttt{MilkyWayPotential(version=``v2'')}.
Where applicable, the action components $J_r$ and $J_z$ are calculated via the St\"ackel fudge approximation \citep{Binney_2012}.
We change the sign of the coordinate system such that stars on prograde orbits have $L_z>0$.

\section{An Overdensity in N-Rich Field Stars}
\label{sec:overdensity}

\begin{figure*}
    \centering
	\includegraphics[width=1.95\columnwidth, alt={}]{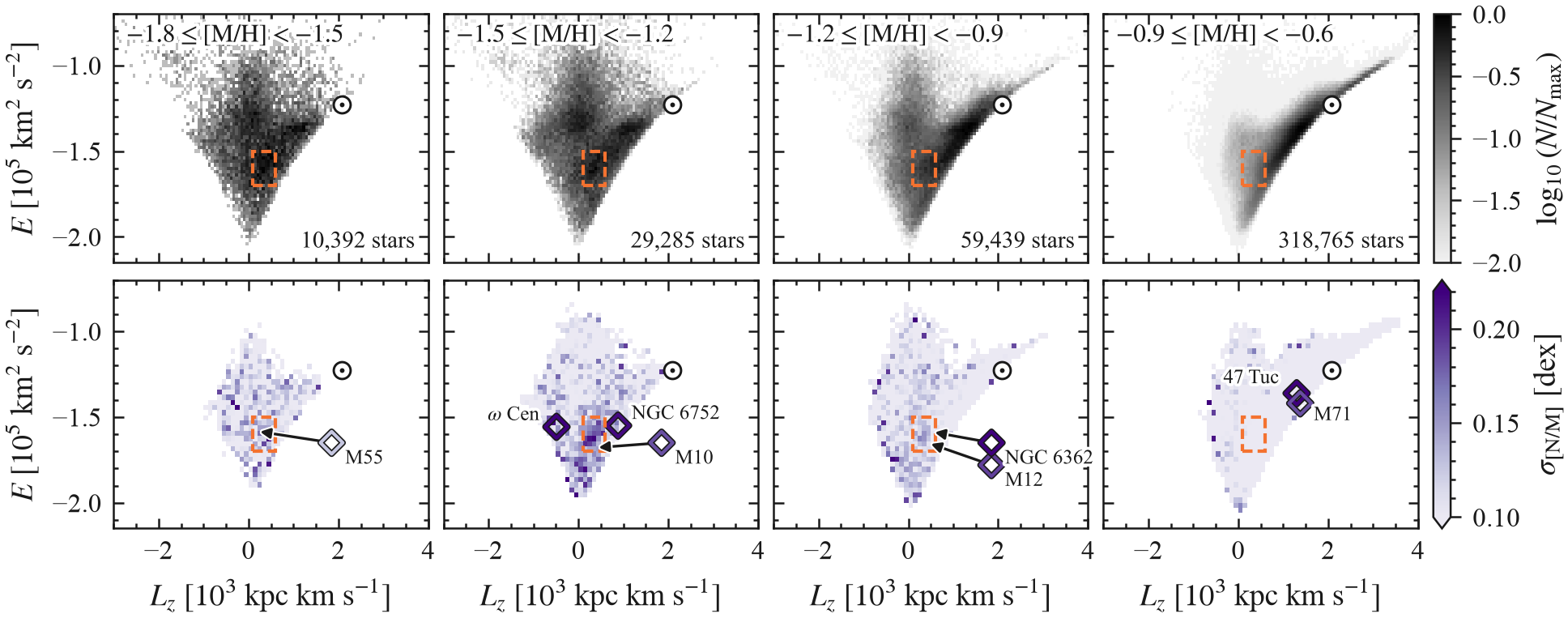}
    \caption{Top row: number density in the energy versus $z-$component of angular momentum ($E$--$L_z$) space of stars used in this work, split into four metallicity bins: $-1.8\leq\mathrm{[M/H]}<-1.5$, $-1.5\leq\mathrm{[M/H]}<-1.2$, $-1.2\leq\mathrm{[M/H]}<-0.9$, and $-0.9\leq\mathrm{[M/H]}<-0.6$, from left to right. Bottom row: the same, but color-coded by the dispersion in [N/M] of each pixel. Several GCs are also included, shown as color-coded unfilled diamonds.
    In every panel, the orange box highlights the region with elevated $\sigma_\mathrm{[N/M]}$ in the $-1.5\leq\mathrm{[M/H]}<-1.2$ panel. 
    }
    \label{fig:ELz}
\end{figure*}

Fig.~\ref{fig:ELz} shows our final sample of stars in the $E$--$L_z$ plane in bins of metallicity, [M/H]. The top panels show stellar density in the $E$--$L_z$ plane and the bottom panel shows the same $E$--$L_z$ plane, now color-coded by the dispersion in [N/M], $\sigma_\mathrm{[N/M]}$. Populations with a significant number of N-rich stars should have higher $\sigma_\mathrm{[N/M]}$, as evidenced by many known GCs showing this signature in the figure (colored diamonds). We identified a clear concentration of high $\sigma_\mathrm{[N/M]}$ at $E \approx -1.62 \times 10^{5}\,\mathrm{km^{2}\,s^{-2}}$ and $L_z \approx 310\,\mathrm{kpc\,km\,s^{-1}}$, making this a promising candidate for coherent GC debris. 

We systematically searched all $E$--$L_z$ pixels and action-space groups in overlapping 0.3-dex metallicity windows for further potential N-rich over-densities, accounting for the number of pixels searched. The clump mentioned above is by far the strongest signal in $E$--$L_z$ pixels and the only group found in action space in any window (none in 100 shuffled catalogues). The other $E$--$L_z$ pixels with an N-rich excess do not form compact groups in action space and are not discussed further in this work.

\subsection{Characterization}

\begin{figure*}
    \centering
	\includegraphics[width=1.95\columnwidth, alt={}]{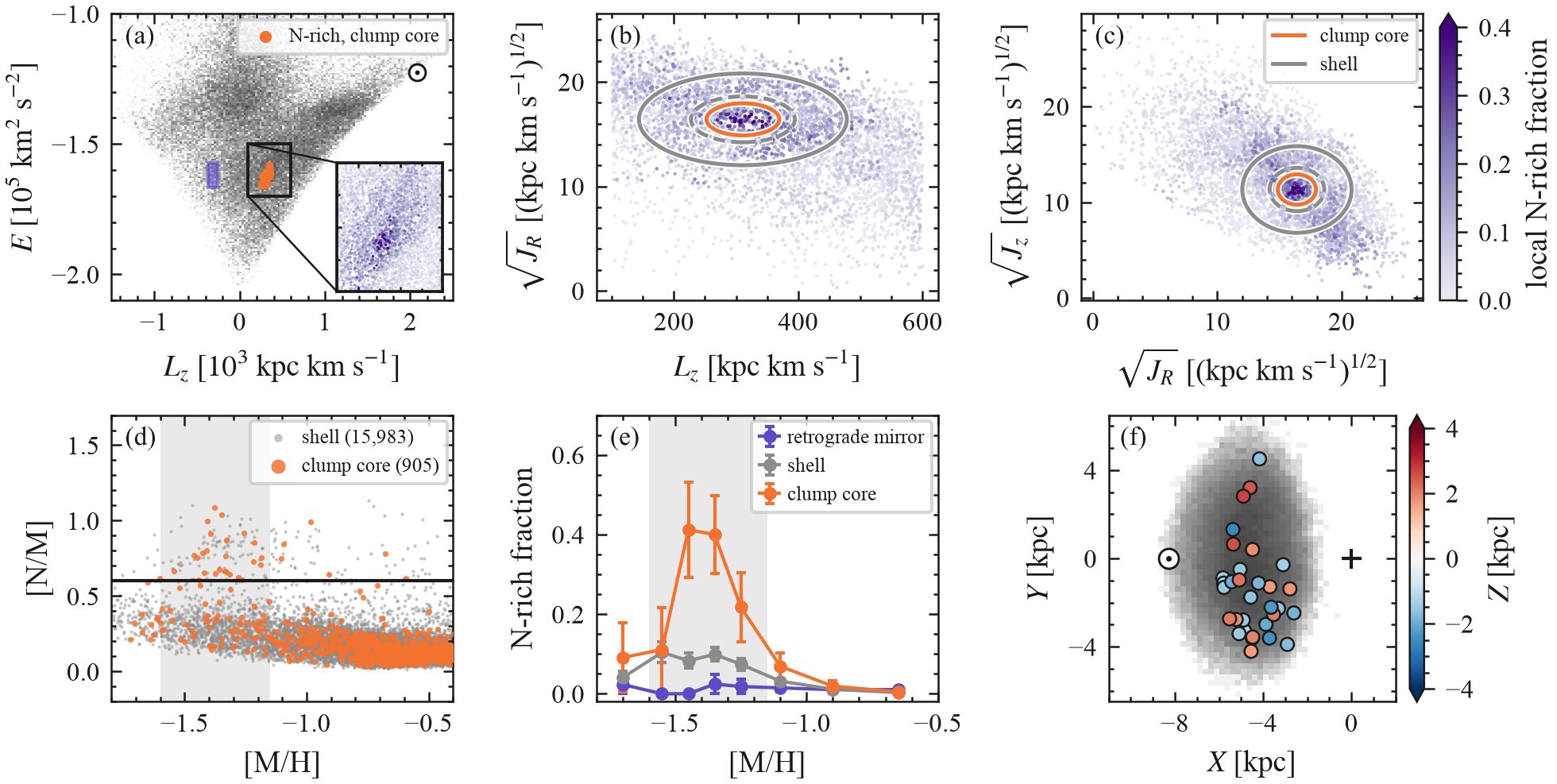}
    \caption{The selection and properties of the clumped N-rich field stars. The top row shows only stars with $-1.6\leq \mathrm{[M/H]}<-1.15$, the bottom row includes stars at all metallicities. (a) Number density in $E$--$L_z$, with the region of interest outlined in black (the orange box of Fig.~\ref{fig:ELz}) and the clumped N-rich stars shown as orange points. A comparison region, mirrored in $E-L_z$, is highlighted in purple. The region of interest in the orange box is also shown as a zoomed-in inset panel, color-coded by the fraction of N-rich stars among a star's 30 nearest neighbors in scaled action space. (b) and (c) $L_z-\sqrt{J_R}$ and $\sqrt{J_R}-\sqrt{J_z}$ planes for stars in the $E$--$L_z$ box, color-coded by the fraction of N-rich stars as in the inset panel in (a). 
    The orange ring marks our clump selection, gray rings mark the inner and outer edges of our comparison `shell' region. 
    (d) [N/M] versus [M/H] for stars in the core (orange) and shell (gray), with the adopted N-rich threshold shown as the black line. (e) The fraction of N-rich stars in the core as well as the shell and retrograde comparison regions as a function of [M/H], with binomial uncertainties. In panels (d) and (e), the gray band indicates $-1.6\leq \mathrm{[M/H]}<-1.15$. (f) Galactic X--Y distribution of N-rich stars in the clump, color-coded by Z, compared to stars in the indicated $E$--$L_z$ box. 
    }
    \label{fig:summary}
\end{figure*}

In Fig.~\ref{fig:summary} we further characterize the new overdensity. Panels (b) and (c) present the action space for the selected box in panel (a), and show that there is a tight clustering of N-rich stars in action space. Given that 1P GC stars are chemically indistinguishable from field-born stars, only the chemically anomalous 2P stars can reliably be identified as having originated in a cluster. To this end, we identify stars with the extreme N-enhancement characteristic of 2P field stars \citep{Martell_2010, Schiavon_2017, Horta_nrich_stars, belokurov_kravstov_nitrogen}.
For the purposes of this work, we define a N-rich star as one which has $\mathrm{[N/M]}>0.6$ see panel (d) of Fig.~\ref{fig:summary}. We tested different definitions of N-rich stars, e.g. using a $2.5\sigma$ outlier cut, which have no impact on the main results presented in this work. Because 2P stars should be C-depleted, we also require N-rich field stars to have $\mathrm{[C/M]}<0.3$; note that stars with [C/M] not reported are not removed. We find 32 stars N-rich stars in total in the action space core, none of which were in the training set. One star of the 32 is in LAMOST \citep{LAMOST, LAMOST_LEGUE} and was used for validation by \cite{ji_dr4_catalog}.

In the bottom row of Fig.~\ref{fig:summary}, we compare the N-rich clump to stars nearby in action space (the `shell'). Panel (e) shows an enhancement of N-rich stars for $-1.5 <$~[M/H]~$<-1.2$, and panel (f) shows where these N-rich stars are located in the Galaxy. On the sky, they are more clustered in $l$ and $b$ than stars in the surrounding action shell, suggesting the debris is not fully phase-mixed yet. The N-rich clump stars are on prograde, eccentric orbits in the inner Galaxy ($r_{\rm apo}\approx6$\,kpc, $z_{\rm max}\approx2$\,kpc), and should have been affected by the bar.

Part of the shell region in action space also appears to be somewhat enhanced in N-rich stars. In panel (c) of Fig.~\ref{fig:summary} there is a diagonal overdensity stretching from lower $\sqrt{J_R}$ and higher $\sqrt{J_z}$ to higher $\sqrt{J_R}$ and lower $\sqrt{J_z}$. The retrograde mirror box shows an even lower N-rich fraction, as shown in panel (e).

\subsection{Validation}

As further validation of the [N/M] used in this work (beyond the check that known GCs also have high [N/M] dispersions, see Fig.~\ref{fig:ELz}, as well as the validation in \citealt{ji_dr4_catalog}), we visually inspected the CN features in the BP/RP spectra of N-rich stars in the region of interest to this work versus N-normal comparison stars with similar stellar parameters after converting them from the original coefficients with \texttt{GaiaXPy}. From this inspection, we can confirm that \textit{en masse}, the CN features of the N-rich field stars typically are slightly stronger than those of comparison stars.

We checked that none of the N-rich stars in the clump are in Gaia DR4's non-single star catalog. We varied the temperature and $\log{g}$ selections (e.g. $T_\mathrm{eff} < 5300$~K or $5100$~K, $\log{g}$ split in two bins), which did not affect the existence of the N-rich clump in action space, and neither did any of the updates to the \citet{ji_dr4_catalog} catalog, between v0.1, v0.4A and v0.6A. The clump stars have an average E(B$-$V) $\approx 0.1$, well within the safe regime of the catalog.

\section{Discussion}
\label{sec:discussion}

\subsection{Globular cluster nature}

\begin{figure}
    \centering
	\includegraphics[width=0.9\hsize,trim={0.0cm 0.3cm 0.0cm 0.0cm}, alt={}]{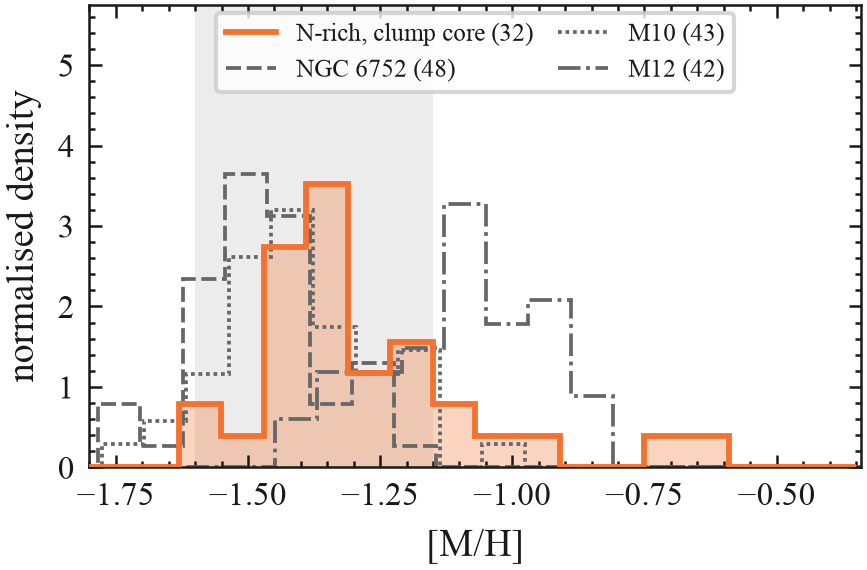}
    \caption{\citet{ji_dr4_catalog} metallicity ([M/H]) distribution of N-rich giants within the region of interest (orange). The gray shading matches Fig.~\ref{fig:summary}.
    Also shown are the [M/H] distributions for members of three GCs \citep{vasiliev_gc} with similar metallicities (black dashed, dotted, and dash-dotted histograms), excluding stars in the \texttt{XGBoost} training set. The number of stars in each structure in the \citet{ji_dr4_catalog} catalog is in the legend.
    }
    \label{fig:MDF}
\end{figure}

Given the elevated concentration of N-rich field stars, we consider the most plausible origin for the structure we identified to be a GC. We name this N-rich structure \emph{\clump}\footnote{``a product of disintegration, destruction, or wearing away : DEBRIS'' \citep{MW_detritus}; alternatively, the planet of the humans in Brandon Sanderson's \textit{Skyward}; alternatively, a troll in Terry Pratchett's \textit{Discword}}. The GC nature is corroborated by the metallicity distribution of the N-rich field stars in the region of interest, shown in Fig.~\ref{fig:MDF}. The median metallicity is [M/H] = $-1.33$ with stars spanning approximately $-1.6\lesssim\mathrm{[M/H]}\lesssim-1.15$. Although this appears to be a larger spread than reported for most typical GCs \citep[e.g., those without substantial internal Fe spreads][]{Bailin_2019}, it is consistent with the metallicity variation observed within any given cluster in this work from the same dataset. In Fig.~\ref{fig:MDF}, NGC 6752, M10, and M12, intact GCs at a similar [M/H] to \clump, have inter-quartile ranges of their member metallicities of 0.13, 0.19, and 0.19~dex, while the \clump N-rich members have a comparable [M/H] inter-quartile range of 0.20~dex. Although \clump is at the top of this range in metallicity spreads, this value could also be inflated by the presence of a few straggler N-rich field stars that occupy the same region but do not originate in \clump. Moreover, the GC NGC 3201 has an interquartile range of its member metallicities of 0.21, indicating that some classical GCs do have similar [M/H] spreads within this catalog.
We therefore suggest that the metallicity distribution of the N-rich stars in \clump is reminiscent of a typical GC.
In known GCs with similar metallicities to the N-rich debris identified in the previous section (NGC~6752, M13, M10 and M5), the N-rich stars tend to be more metal-rich than the N-normal stars by $\sim 0.05$--$0.1$~dex in the \citet{ji_dr4_catalog} catalog.

 \begin{figure*}
 	  \includegraphics[width=1.9\columnwidth, alt={}]{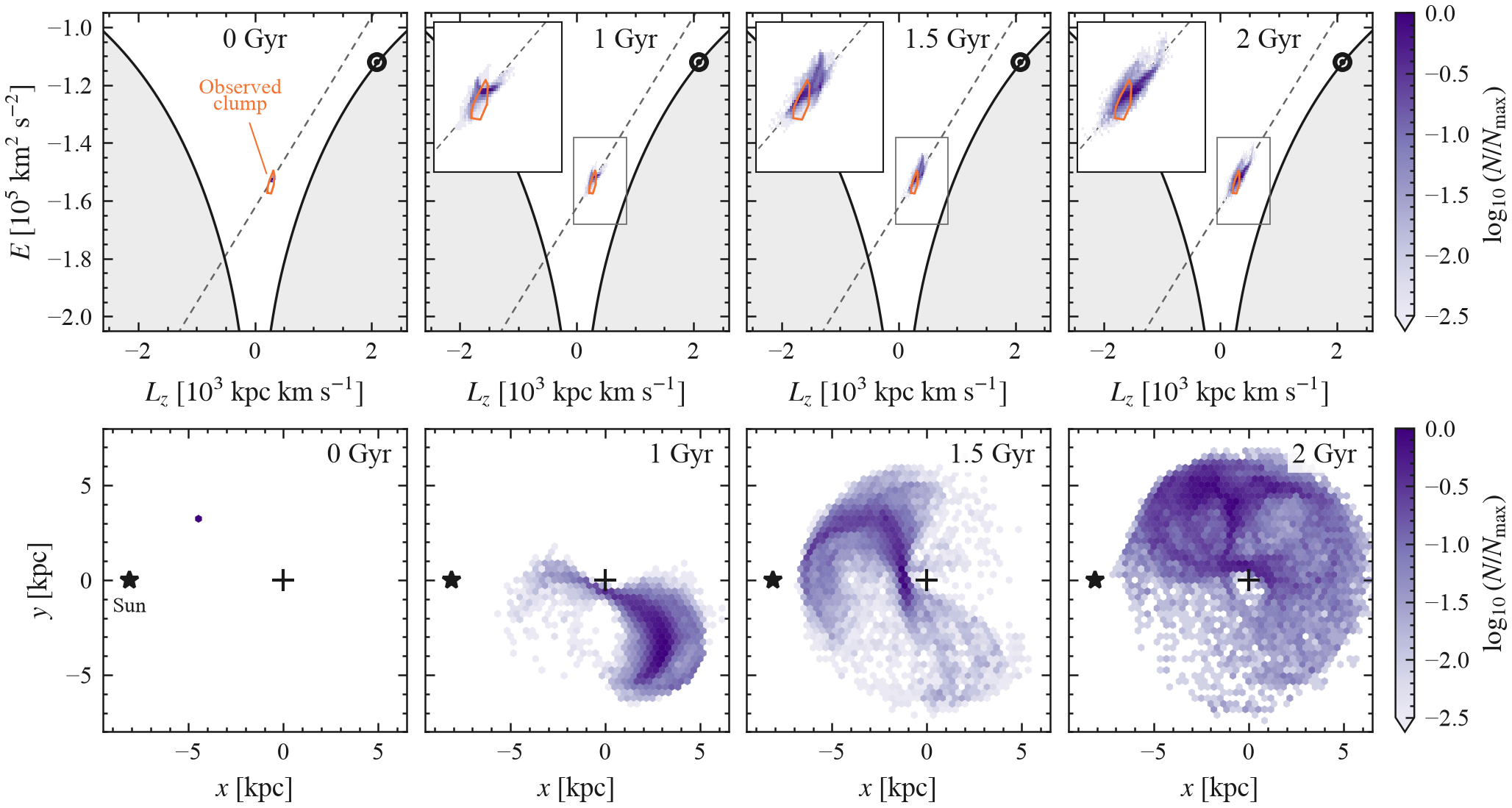}
     \caption{Results from the simulation described in the main text. Top row: the density histogram shows the location of debris from a $10^5~\mathrm{M_\odot}$ GC in the $E$--$L_z$ plane at time steps 0, 1, 1.5, and 2~Gyr after dissolving. The orange polygon indicates the region containing the N-rich \clump stars adapted to this MW potential \citep{Hunter_2024}. Solid black lines indicate circular orbits with positive and negative $L_z$, the Solar location is marked and the dashed line marks constant Jacobi energy through the clump. The bottom panel shows the density of simulated test particles in the Galactocentric X-Y plane at each time step.
     }
     \label{fig:gc_dissolution}
 \end{figure*}

Intact GCs in the Milky Way with 2P stars also have 1P stars, which are chemically indistinguishable from typical field stars. We therefore might expect an excess of N-normal stars at the same metallicity and actions as \clump. We test this by counting N-normal and N-rich stars with $-1.5 \leq \mathrm{[M/H]} < -1.2$ in the action-space core and comparing with two reference regions: the surrounding shell and the rest of the $E$--$L_z$ box in Fig.~\ref{fig:summary}. We scale the references to the core using all stars with $-1.0 \leq \mathrm{[M/H]} < -0.3$, where \clump contributes none. 
The core has 43 N-normal stars, where 41.3 would be expected compared to the shell, which is an excess of $+1.7 \pm 6.9$. Compared to the whole box the N-normal excess is $+8.9 \pm 6.7$, although this may partly be due to a smooth metallicity gradient across the box. There does therefore not appear to be an excess of N-normal stars in the core. How likely is this given N-rich fractions in known clusters in the same dataset? The median N-rich fraction $f$ is 0.33 for stars not in the training sample based on 7 clusters between $-1.8 < \mathrm{[M/H]} < -0.8$, excluding training sample stars\footnote{Our $f$ are systematically lower than published 2P fractions by \citet{Milone_2017}, typically by a factor of $\sim$2, but correlate well with them (Spearman $\rho = 0.89$, $p < 0.001$ for those 7 clusters plus 3 more metal-rich ones). Since $f$ is derived from the same catalog for GCs and field stars, it already accounts for the incompleteness.}. Compared to this, the number of N-normal stars in the core is lower than expected at the $3\sigma$ level ($\sim$80 against 43 observed). Only clusters with very high $f$, such as NGC~6752 and M13 ($f \approx 0.7-0.8$) remain consistent. 
Many, but not all, GCs in the Milky Way have 2P stars more centrally concentrated than 1P stars \citep{Leitinger_2023}, and it is possible that \clump' 1P stars were stripped earlier, with the densest component that dissolved last containing mostly 2P stars still clustered.

\subsection{The origin of Detritus}

We first investigate whether \clump could have originated from a known GC. The closest GC in $(L_z,E)$ space is M4. We run a test simulation to see whether its debris could match the actions and spatial distributions of \clump. We use a Milky Way potential fitted to bar resonances in DR4 by \citet{Dillamore_2026}, with a bar that rotates with a pattern speed consistent with that study. We strip stars from M4 using a method based on that of \citet{Fardal_2015}, with a tidal field-dependent stripping rate. Different realizations are drawn from the uncertainty on M4's phase space location at a few different bar pattern speeds. In some realizations the distribution of tidal debris can approximately resemble that of \clump in configuration and action space, if it was stripped $\gtrsim 1.5$~Gyr ago. However, with a reported literature metallicity of $\mathrm{[Fe/H]}=-1.16$ \citep{Harris_2010} the metallicities between the \clump stars and M4 are significantly discrepant\footnote{M4 has $\mathrm{[M/H]}=-0.90$ in the \citet{ji_dr4_catalog} catalog with the quality cuts applied in this work, but it is located in a high-extinction region and the catalog's metallicities are biased there.}. There also does not appear to be any recently stripped material near M4 in Gaia DR4 so there is no evidence it is currently disrupting. 
There are some other GCs near \clump in $E$--$L_z$, but they have less eccentric or more inclined orbits and match less well. 

It seems likely that \clump originated in a GC on an M4-like orbit, but with a lower metallicity and no remaining surviving GC. We therefore make a rough estimate of how recently this parent GC disrupted completely to match the observed orbital properties of \clump. 
The effects of dynamical friction acting on GCs and the Galactic bar acting on both GCs and field stars mean the debris from a cluster are unlikely to maintain the same integrals of motion over long timescales \citep{Dillamore_2025_bar, Woudenberg_2025_bar, Kane_2026_GC_clustering}. This especially affects the inner Galaxy, where \clump is located.
We therefore appear to observe \clump in a unique intermediate stage between an intact GC, tidal tails, or stream but prior to complete phase mixing into the halo.

To test approximately how long after dissolution we are observing \clump, we run a simple simulation of a GC dissolving in the MW potential described in \citet{Hunter_2024} with a Galactic bar following the density profile described by \citet{Sormani_2022}. The bar is given a constant pattern speed of $\Omega_\mathrm{b}=33~\mathrm{km~s^{-1}~kpc^{-1}}$, approximately consistent with recent literature estimates \citep{Binney_2020,Zhang_2024_bar,Dillamore_2025_dynamical_streams,Chiba_2021}. We model the cluster as a \citet{Plummer_1911} sphere with total mass
$M = 10^{5}\,{\rm M}_{\odot}$ and half-mass radius $r_{\rm h} = 4$~pc. We sample 20\,000 equal-mass test particles from its isotropic distribution function using the standard rejection method
\citep[e.g.][]{Aarseth_1974}. Because the test particles have no self gravity, the cluster dissolves as the simulation begins, at $t=0~\mathrm{Gyr}$. The simulation then proceeds for 5~Gyr in the barred potential. We emphasize that this is only a simple test designed to show the approximate rate at which debris from a disrupted GC will disperse in a rotating, barred potential.

In Fig.~\ref{fig:gc_dissolution}, we show the debris of the simulated disrupted GC in the $E$--$L_z$ and $x$--$Y$ planes 0, 1, 1.5, and 2~Gyr after cluster dissolution. 
The orange contours show the current location of the N-rich field giants in this potential, although we note that incompleteness in our observed sample of \clump and also the uncertainties on the orbital properties of the member stars make this comparison imperfect. The debris is initially compact, as is to be expected immediately after escaping the cluster, and then disperses along lines of constant Jacobi energy, $E_\mathrm{J}=E-\Omega_\mathrm{b}L_z$, due to the effects of the bar, as described in \citet{Dillamore_2025_bar}. Interestingly, as is evident in panel (a) of Fig.~\ref{fig:summary}, although the main core of \clump is a ``clump'' in $E-L_z$, the overall region of increased N-rich star density does appear to roughly trace a diagonal, or along some line of constant Jacobi energy.
At $\sim1$~Gyr, the extent of the simulated cluster debris approximately matches the observed extent of the N-rich field stars. 
By 2~Gyr, the cluster debris in the $E$--$L_z$ plane clearly exceeds the contours defining the current extent of the N-rich field stars of \clump, modified for this potential. A very tentative estimate for the time since dissolution for \clump is therefore $<2$~Gyr. Based on the distribution of the debris in Fig.~\ref{fig:gc_dissolution}, the time since dissolution may be even shorter, but given the limitations of our tests, we do not make any stronger claims here.

\clump overlaps in $E$--$L_z$ with the `Shiva' structure identified by \citet{Malhan_Rix_2024}, which roughly corresponds to the black box in Fig.~\ref{fig:summary}a. The authors suggest this may be the result of an early building block of the Milky Way, although chemically it is indistinguishable from in-situ stars, or the result of resonant orbit trapping by the bar. At the metallicity of \clump, [$\alpha$/M] in the \citet{ji_dr4_catalog} catalog has limited sensitivity for distinguishing in-situ from accreted stars. After correcting for the $0.05$--$0.1$~dex lower [$\alpha$/M] of N-rich relative to N-normal stars in known clusters we find in the catalog, the [$\alpha$/M] of \clump\ is consistent with either origin.

\subsection{Outlook}

Our discovery of \clump marks the first example of a structure primarily identified using nitrogen abundances combined with kinematics. Due to the short orbital period and the influence of the bar, inner Galaxy debris like \clump is only coherent for a relatively short time ($\lesssim 2$~Gyr according to our simulation, although this is only a rough estimate). The number of structures like \clump at any time traces the rate at which clusters are dissolving recently. There is still an open question regarding the missing 1P stars in \clump, which could be explained if the parent cluster had a very high initial 2P fraction and/or a very concentrated 2P population. Follow-up spectroscopy can confirm whether the stars in \clump show further evidence of the multiple stellar population phenomenon (e.g. in Na, Al, Mg). APOGEE has already been crucial in finding N-rich stars in the field \citep{Martell_2016, Schiavon_2017, Horta_nrich_stars}, and upcoming large spectroscopic surveys such as 4MOST \citep{4most} and WEAVE \citep{weave} extend this type of work to the optical and to fainter and more distant stars. 

\section*{Acknowledgments}

This work was developed in part at the Gaia DR4 mini sprint, held at the University of Surrey on 3–4 December 2026.

SGK acknowledges PhD funding from the Marshall Scholarship, with joint support from the Marshall Aid Commemoration Commission, the Cambridge Trust, and Trinity College, Cambridge.
AAA is supported by a Royal Society University Research Fellowship [URF$\backslash$R1$\backslash$261504]. AMD acknowledges support from the Science \& Technology Facilities Council (STFC) (grant UKRI5120). APJ and HDA acknowledge support from the Alfred P. Sloan Research Fellowship and NSF AST-2510795. APJ acknowledges the support of the NSF-Simons AI-Institute for the Sky (SkAI) via grants NSF AST-2421845 and Simons Foundation MPS-AI-00010513.

This work has made use of data from the European Space Agency (ESA) mission Gaia (\url{https://www.cosmos.esa.int/gaia}), processed by the Gaia Data Processing and Analysis Consortium (DPAC, \url{https://www.cosmos.esa.int/web/gaia/dpac/consortium}). Funding for the DPAC has been provided by national institutions, in particular the institutions participating in the Gaia Multilateral Agreement.

This project was developed in part at the 2026 Gaia Relay in New York City, hosted by the Center for Computational Astrophysics of the Flatiron Institute. This project was developed in part at the 2026 Gaia Relay in Chicago, hosted by the NSF-Simons SkAI Institute (NSF AST-2421845 and MPS-AI-00010513), the Kavli Institute for Cosmological Physics, and the Center for Interdisciplinary Exploration and Research in Astrophysics. This work used computing resources and data services provided by the Flatiron Institute, including the Gaia DR4 mirror and computing infrastructure supported by the Scientific Computing Core at the Flatiron Institute, a division of the Simons Foundation. This work was completed in part with resources provided by the University of Chicago’s Research Computing Center.

Funding for the Sloan Digital Sky Survey V has been provided by the Alfred P. Sloan Foundation, the Heising-Simons Foundation, the National Science Foundation, and the Participating Institutions. SDSS acknowledges support and resources from the Center for High-Performance Computing at the University of Utah. SDSS telescopes are located at Apache Point Observatory, funded by the Astrophysical Research Consortium and operated by New Mexico State University, and at Las Campanas Observatory, operated by the Carnegie Institution for Science. The SDSS web site is \url{www.sdss.org}. 

SDSS is managed by the Astrophysical Research Consortium for the Participating Institutions of the SDSS Collaboration, including the Carnegie Institution for Science, Chilean National Time Allocation Committee (CNTAC) ratified researchers, Caltech, the Gotham Participation Group, Harvard University, Heidelberg University, The Flatiron Institute,  The Johns Hopkins University, L’Ecole polytechnique fédérale de Lausanne (EPFL), Leibniz-Institut für Astrophysik Potsdam (AIP), Max-Planck-Institut für Astronomie (MPIA Heidelberg), Max-Planck-Institut für Extraterrestrische Physik (MPE), Nanjing University, National Astronomical Observatories of China (NAOC), New Mexico State University, The Ohio State University, Pennsylvania State University, Smithsonian Astrophysical Observatory, Space Telescope Science Institute (STScI), the Stellar Astrophysics Participation Group, Universidad Nacional Autónoma de México (UNAM), University of Arizona, University of Colorado Boulder, University of Illinois at Urbana-Champaign, University of Toronto, University of Utah, University of Virginia, Yale University, and Yunnan University.  

The AI tool Claude was used to assist with data exploration, code development and plotting, as well as for drafts of small portions of the text. The vast majority of the paper was written by the authors. All results were checked by the authors, who take full responsibility for the work presented in this paper. 

\section*{Data Availability}

All data used in this work is publicly available. The final analysis code will be made public upon acceptance of this draft.
 



\bibliographystyle{mnras}
\bibliography{bibliography}

\begin{thebibliography}{}
\makeatletter
\relax
\def\mn@urlcharsother{\let\do\@makeother \do\$\do\&\do\#\do\^\do\_\do\%\do\~}
\def\mn@doi{\begingroup\mn@urlcharsother \@ifnextchar [ {\mn@doi@} {\mn@doi@[]}}
\def\mn@doi@[#1]#2{\def\@tempa{#1}\ifx\@tempa\@empty \href {http://dx.doi.org/#2} {doi:#2}\else \href {http://dx.doi.org/#2} {#1}\fi \endgroup}
\def\mn@eprint#1#2{\mn@eprint@#1:#2::\@nil}
\def\mn@eprint@arXiv#1{\href {http://arxiv.org/abs/#1} {{\tt arXiv:#1}}}
\def\mn@eprint@dblp#1{\href {http://dblp.uni-trier.de/rec/bibtex/#1.xml} {dblp:#1}}
\def\mn@eprint@#1:#2:#3:#4\@nil{\def\@tempa {#1}\def\@tempb {#2}\def\@tempc {#3}\ifx \@tempc \@empty \let \@tempc \@tempb \let \@tempb \@tempa \fi \ifx \@tempb \@empty \def\@tempb {arXiv}\fi \@ifundefined {mn@eprint@\@tempb}{\@tempb:\@tempc}{\expandafter \expandafter \csname mn@eprint@\@tempb\endcsname \expandafter{\@tempc}}}

\bibitem[\protect\citeauthoryear{{Aarseth}, {Henon}  \& {Wielen}}{{Aarseth} et~al.}{1974}]{Aarseth_1974}
{Aarseth} S.~J.,  {Henon} M.,   {Wielen} R.,  1974, \aap, \href {https://scixplorer.org/abs/1974A&A....37..183A} {37, 183}

\bibitem[\protect\citeauthoryear{{Adamo} et~al.,}{{Adamo} et~al.}{2024}]{Adamo_2024}
{Adamo} A.,  et~al., 2024, \mn@doi [\nat] {10.1038/s41586-024-07703-7}, \href {https://ui.adsabs.harvard.edu/abs/2024Natur.632..513A} {632, 513}

\bibitem[\protect\citeauthoryear{{Andrae}, {Rix}  \& {Chandra}}{{Andrae} et~al.}{2023}]{andrae_2023}
{Andrae} R.,  {Rix} H.-W.,   {Chandra} V.,  2023, \mn@doi [\apjs] {10.3847/1538-4365/acd53e}, \href {https://ui.adsabs.harvard.edu/abs/2023ApJS..267....8A} {267, 8}

\bibitem[\protect\citeauthoryear{{Ardern-Arentsen}, {Kane}, {Belokurov}, {Matsuno}, {Montelius}, {Monty}  \& {Sanders}}{{Ardern-Arentsen} et~al.}{2025}]{Ardern-Arentsen_2025}
{Ardern-Arentsen} A.,  {Kane} S.~G.,  {Belokurov} V.,  {Matsuno} T.,  {Montelius} M.,  {Monty} S.,   {Sanders} J.~L.,  2025, \mn@doi [\mnras] {10.1093/mnras/staf096}, \href {https://scixplorer.org/abs/2025MNRAS.537.1984A} {537, 1984}

\bibitem[\protect\citeauthoryear{{Bailin}}{{Bailin}}{2019}]{Bailin_2019}
{Bailin} J.,  2019, \mn@doi [\apjs] {10.3847/1538-4365/ab4812}, \href {https://scixplorer.org/abs/2019ApJS..245....5B} {245, 5}

\bibitem[\protect\citeauthoryear{{Bastian} \& {Lardo}}{{Bastian} \& {Lardo}}{2018}]{Bastian_multiple_pops_in_GC}
{Bastian} N.,  {Lardo} C.,  2018, \mn@doi [\araa] {10.1146/annurev-astro-081817-051839}, \href {https://ui.adsabs.harvard.edu/abs/2018ARA&A..56...83B} {56, 83}

\bibitem[\protect\citeauthoryear{{Baumgardt}}{{Baumgardt}}{2001}]{Baumgardt_2001}
{Baumgardt} H.,  2001, \mn@doi [\mnras] {10.1046/j.1365-8711.2001.04272.x}, \href {https://scixplorer.org/abs/2001MNRAS.325.1323B} {325, 1323}

\bibitem[\protect\citeauthoryear{{Baumgardt} \& {Makino}}{{Baumgardt} \& {Makino}}{2003}]{Baumgardt_Makino_2003}
{Baumgardt} H.,  {Makino} J.,  2003, \mn@doi [\mnras] {10.1046/j.1365-8711.2003.06286.x}, \href {https://ui.adsabs.harvard.edu/abs/2003MNRAS.340..227B} {340, 227}

\bibitem[\protect\citeauthoryear{{Belokurov} \& {Kravtsov}}{{Belokurov} \& {Kravtsov}}{2023}]{belokurov_kravstov_nitrogen}
{Belokurov} V.,  {Kravtsov} A.,  2023, \mn@doi [\mnras] {10.1093/mnras/stad2241}, \href {https://ui.adsabs.harvard.edu/abs/2023MNRAS.525.4456B} {525, 4456}

\bibitem[\protect\citeauthoryear{{Belokurov} et~al.,}{{Belokurov} et~al.}{2006}]{Belokurov_2006}
{Belokurov} V.,  et~al., 2006, \mn@doi [\apjl] {10.1086/504797}, \href {https://scixplorer.org/abs/2006ApJ...642L.137B} {642, L137}

\bibitem[\protect\citeauthoryear{{Binney}}{{Binney}}{2012}]{Binney_2012}
{Binney} J.,  2012, \mn@doi [\mnras] {10.1111/j.1365-2966.2012.21757.x}, \href {https://ui.adsabs.harvard.edu/abs/2012MNRAS.426.1324B} {426, 1324}

\bibitem[\protect\citeauthoryear{{Binney}}{{Binney}}{2020}]{Binney_2020}
{Binney} J.,  2020, \mn@doi [\mnras] {10.1093/mnras/staa1103}, \href {https://ui.adsabs.harvard.edu/abs/2020MNRAS.495..895B} {495, 895}

\bibitem[\protect\citeauthoryear{{Bonaca} \& {Price-Whelan}}{{Bonaca} \& {Price-Whelan}}{2025}]{Bonaca_streams_gaia}
{Bonaca} A.,  {Price-Whelan} A.~M.,  2025, \mn@doi [New Astron. Rev.] {10.1016/j.newar.2024.101713}, 100, 101713

\bibitem[\protect\citeauthoryear{{Brodie} \& {Strader}}{{Brodie} \& {Strader}}{2006}]{Brodie_Strader_2006}
{Brodie} J.~P.,  {Strader} J.,  2006, \mn@doi [\araa] {10.1146/annurev.astro.44.051905.092441}, 44, 193

\bibitem[\protect\citeauthoryear{{Carretta} et~al.,}{{Carretta} et~al.}{2009a}]{Carretta_2009b}
{Carretta} E.,  et~al., 2009a, \mn@doi [\aap] {10.1051/0004-6361/200912096}, \href {https://ui.adsabs.harvard.edu/abs/2009A&A...505..117C} {505, 117}

\bibitem[\protect\citeauthoryear{{Carretta}, {Bragaglia}, {Gratton}  \& {Lucatello}}{{Carretta} et~al.}{2009b}]{Carretta_2009a}
{Carretta} E.,  {Bragaglia} A.,  {Gratton} R.,   {Lucatello} S.,  2009b, \mn@doi [\aap] {10.1051/0004-6361/200912097}, \href {https://ui.adsabs.harvard.edu/abs/2009A&A...505..139C} {505, 139}

\bibitem[\protect\citeauthoryear{Chen \& Guestrin}{Chen \& Guestrin}{2016}]{xgboost}
Chen T.,  Guestrin C.,  2016, in Proceedings of the 22nd ACM SIGKDD International Conference on Knowledge Discovery and Data Mining. KDD '16.
Association for Computing Machinery, New York, NY, USA, p. 785–794, \mn@doi{10.1145/2939672.2939785}, \url {https://doi.org/10.1145/2939672.2939785}

\bibitem[\protect\citeauthoryear{{Chiba} \& {Sch{\"o}nrich}}{{Chiba} \& {Sch{\"o}nrich}}{2021}]{Chiba_2021}
{Chiba} R.,  {Sch{\"o}nrich} R.,  2021, \mn@doi [\mnras] {10.1093/mnras/stab1094}, \href {https://ui.adsabs.harvard.edu/abs/2021MNRAS.505.2412C} {505, 2412}

\bibitem[\protect\citeauthoryear{{De Angeli} et~al.,}{{De Angeli} et~al.}{2023}]{gaia_bprp_processing}
{De Angeli} F.,  et~al., 2023, \mn@doi [\aap] {10.1051/0004-6361/202243680}, \href {https://ui.adsabs.harvard.edu/abs/2023A&A...674A...2D} {674, A2}

\bibitem[\protect\citeauthoryear{{Deng} et~al.,}{{Deng} et~al.}{2012}]{LAMOST_LEGUE}
{Deng} L.-C.,  et~al., 2012, \mn@doi [Research in Astronomy and Astrophysics] {10.1088/1674-4527/12/7/003}, \href {https://ui.adsabs.harvard.edu/abs/2012RAA....12..735D} {12, 735}

\bibitem[\protect\citeauthoryear{{Dillamore} \& {Sanders}}{{Dillamore} \& {Sanders}}{2025}]{Dillamore_2025_bar}
{Dillamore} A.~M.,  {Sanders} J.~L.,  2025, \mn@doi [\mnras] {10.1093/mnras/staf1264}, 542, 1331

\bibitem[\protect\citeauthoryear{{Dillamore}, {Sanders}, {Belokurov}  \& {Zhang}}{{Dillamore} et~al.}{2025}]{Dillamore_2025_dynamical_streams}
{Dillamore} A.~M.,  {Sanders} J.~L.,  {Belokurov} V.,   {Zhang} H.,  2025, \mn@doi [\mnras] {10.1093/mnras/staf965}, \href {https://ui.adsabs.harvard.edu/abs/2025MNRAS.541..214D} {541, 214}

\bibitem[\protect\citeauthoryear{Dillamore, Davies  \& Hunt}{Dillamore et~al.}{2026}]{Dillamore_2026}
Dillamore A.~M.,  Davies E.~Y.,   Hunt J. A.~S.,  2026, Tuning the Milky Way with bar resonances in Gaia DR4 (\mn@eprint {arXiv} {2612.25297}), \url {https://arxiv.org/abs/2612.25297}

\bibitem[\protect\citeauthoryear{{Dodd}, {Callingham}, {Helmi}, {Matsuno}, {Ruiz-Lara}, {Balbinot}  \& {L{\"o}vdal}}{{Dodd} et~al.}{2023}]{Dodd_2023}
{Dodd} E.,  {Callingham} T.~M.,  {Helmi} A.,  {Matsuno} T.,  {Ruiz-Lara} T.,  {Balbinot} E.,   {L{\"o}vdal} S.,  2023, \mn@doi [\aap] {10.1051/0004-6361/202244546}, \href {https://scixplorer.org/abs/2023A&A...670L...2D} {670, L2}

\bibitem[\protect\citeauthoryear{{Dodd}, {Matsuno}, {Helmi}, {Balbinot}, {Callingham}, {Starkenburg}, {Woudenberg}  \& {Ruiz-Lara}}{{Dodd} et~al.}{2025}]{Dodd_2025}
{Dodd} E.,  {Matsuno} T.,  {Helmi} A.,  {Balbinot} E.,  {Callingham} T.~M.,  {Starkenburg} E.,  {Woudenberg} H.~C.,   {Ruiz-Lara} T.,  2025, \mn@doi [\aap] {10.1051/0004-6361/202554252}, \href {https://scixplorer.org/abs/2025A&A...700A.154D} {700, A154}

\bibitem[\protect\citeauthoryear{{Fallows} \& {Sanders}}{{Fallows} \& {Sanders}}{2024}]{fallows_sanders_bprp}
{Fallows} C.~P.,  {Sanders} J.~L.,  2024, \mn@doi [\mnras] {10.1093/mnras/stae1303}, \href {https://ui.adsabs.harvard.edu/abs/2024MNRAS.531.2126F} {531, 2126}

\bibitem[\protect\citeauthoryear{{Fardal}, {Huang}  \& {Weinberg}}{{Fardal} et~al.}{2015}]{Fardal_2015}
{Fardal} M.~A.,  {Huang} S.,   {Weinberg} M.~D.,  2015, \mn@doi [\mnras] {10.1093/mnras/stv1198}, \href {https://scixplorer.org/abs/2015MNRAS.452..301F} {452, 301}

\bibitem[\protect\citeauthoryear{{Gaia Collaboration} et~al.,}{{Gaia Collaboration} et~al.}{2016}]{gaia_mission}
{Gaia Collaboration} et~al., 2016, \mn@doi [\aap] {10.1051/0004-6361/201629272}, \href {https://ui.adsabs.harvard.edu/abs/2016A&A...595A...1G} {595, A1}

\bibitem[\protect\citeauthoryear{{Garc{\'\i}a P{\'e}rez} et~al.,}{{Garc{\'\i}a P{\'e}rez} et~al.}{2016}]{aspcap}
{Garc{\'\i}a P{\'e}rez} A.~E.,  et~al., 2016, \mn@doi [\aj] {10.3847/0004-6256/151/6/144}, \href {https://scixplorer.org/abs/2016AJ....151..144G} {151, 144}

\bibitem[\protect\citeauthoryear{{Gnedin} \& {Ostriker}}{{Gnedin} \& {Ostriker}}{1997}]{Gnedin_Ostriker_1997}
{Gnedin} O.~Y.,  {Ostriker} J.~P.,  1997, \mn@doi [\apj] {10.1086/303441}, 474, 223

\bibitem[\protect\citeauthoryear{{Gratton}, {Sneden}  \& {Carretta}}{{Gratton} et~al.}{2004}]{Gratton_2004}
{Gratton} R.,  {Sneden} C.,   {Carretta} E.,  2004, \mn@doi [\araa] {10.1146/annurev.astro.42.053102.133945}, \href {https://ui.adsabs.harvard.edu/abs/2004ARA&A..42..385G} {42, 385}

\bibitem[\protect\citeauthoryear{{Gratton}, {Bragaglia}, {Carretta}, {D'Orazi}, {Lucatello}  \& {Sollima}}{{Gratton} et~al.}{2019}]{Gratton_what_is_GC}
{Gratton} R.,  {Bragaglia} A.,  {Carretta} E.,  {D'Orazi} V.,  {Lucatello} S.,   {Sollima} A.,  2019, \mn@doi [\aapr] {10.1007/s00159-019-0119-3}, \href {https://ui.adsabs.harvard.edu/abs/2019A&ARv..27....8G} {27, 8}

\bibitem[\protect\citeauthoryear{{Hanke}, {Koch}, {Prudil}, {Grebel}  \& {Bastian}}{{Hanke} et~al.}{2020}]{Hanke2020_method}
{Hanke} M.,  {Koch} A.,  {Prudil} Z.,  {Grebel} E.~K.,   {Bastian} U.,  2020, \mn@doi [\aap] {10.1051/0004-6361/202037853}, \href {https://ui.adsabs.harvard.edu/abs/2020A&A...637A..98H} {637, A98}

\bibitem[\protect\citeauthoryear{{Harris}}{{Harris}}{2010}]{Harris_2010}
{Harris} W.~E.,  2010, \mn@doi [arXiv e-prints] {10.48550/arXiv.1012.3224}, \href {https://ui.adsabs.harvard.edu/abs/2010arXiv1012.3224H} {p. arXiv:1012.3224}

\bibitem[\protect\citeauthoryear{{Hattori}}{{Hattori}}{2024}]{Hattori_2024}
{Hattori} K.,  2024, \mn@doi [arXiv e-prints] {10.48550/arXiv.2404.01269}, \href {https://ui.adsabs.harvard.edu/abs/2024arXiv240401269H} {p. arXiv:2404.01269}

\bibitem[\protect\citeauthoryear{{Helmi} \& {White}}{{Helmi} \& {White}}{1999}]{Helmi_White_1999}
{Helmi} A.,  {White} S.~D.~M.,  1999, \mn@doi [\mnras] {10.1046/j.1365-8711.1999.02616.x}, 307, 495

\bibitem[\protect\citeauthoryear{{Horta} et~al.,}{{Horta} et~al.}{2021}]{Horta_nrich_stars}
{Horta} D.,  et~al., 2021, \mn@doi [\mnras] {10.1093/mnras/staa3598}, \href {https://ui.adsabs.harvard.edu/abs/2021MNRAS.500.5462H} {500, 5462}

\bibitem[\protect\citeauthoryear{{Hunter} et~al.,}{{Hunter} et~al.}{2024}]{Hunter_2024}
{Hunter} G.~H.,  et~al., 2024, \mn@doi [\aap] {10.1051/0004-6361/202450000}, \href {https://scixplorer.org/abs/2024A&A...692A.216H} {692, A216}

\bibitem[\protect\citeauthoryear{{Ibata} et~al.,}{{Ibata} et~al.}{2021}]{Ibata_2021}
{Ibata} R.,  et~al., 2021, \mn@doi [\apj] {10.3847/1538-4357/abfcc2}, 914, 123

\bibitem[\protect\citeauthoryear{Ji et~al.,}{Ji et~al.}{2026}]{ji_dr4_catalog}
Ji A.,  et~al., 2026, All The Stars: Transferring SDSS-V Stellar Parameters and Chemical Abundances to Gaia DR4 XP Spectra, \mn@doi{10.5281/zenodo.25065851}, \url {https://doi.org/10.5281/zenodo.25065851}

\bibitem[\protect\citeauthoryear{{Jin} et~al.,}{{Jin} et~al.}{2024}]{weave}
{Jin} S.,  et~al., 2024, \mn@doi [\mnras] {10.1093/mnras/stad557}, \href {https://scixplorer.org/abs/2024MNRAS.530.2688J} {530, 2688}

\bibitem[\protect\citeauthoryear{{Kane}, {Belokurov}, {Cranmer}, {Monty}, {Zhang}  \& {Ardern-Arentsen}}{{Kane} et~al.}{2025}]{Kane_2024}
{Kane} S.~G.,  {Belokurov} V.,  {Cranmer} M.,  {Monty} S.,  {Zhang} H.,   {Ardern-Arentsen} A.,  2025, \mn@doi [\mnras] {10.1093/mnras/stae2689}, \href {https://ui.adsabs.harvard.edu/abs/2025MNRAS.536.2507K} {536, 2507}

\bibitem[\protect\citeauthoryear{{Kane}, {Belokurov}, {Monty}, {Baumgardt}, {Filion}, {Kravtsov}, {Myeong}  \& {Zhang}}{{Kane} et~al.}{2026}]{Kane_2026_GC_clustering}
{Kane} S.~G.,  {Belokurov} V.,  {Monty} S.,  {Baumgardt} H.,  {Filion} C.,  {Kravtsov} A.,  {Myeong} G.,   {Zhang} H.,  2026, \mn@doi [\mnras] {10.1093/mnras/staf2272}, 546, staf2272

\bibitem[\protect\citeauthoryear{{Kollmeier} et~al.,}{{Kollmeier} et~al.}{2026}]{Kollmeier2026}
{Kollmeier} J.~A.,  et~al., 2026, \mn@doi [\aj] {10.3847/1538-3881/ae0576}, \href {https://scixplorer.org/abs/2026AJ....171...52K} {171, 52}

\bibitem[\protect\citeauthoryear{{Lagioia} et~al.,}{{Lagioia} et~al.}{2024}]{Lagioia_2024}
{Lagioia} E.~P.,  et~al., 2024, \mn@doi [arXiv e-prints] {10.48550/arXiv.2406.16824}, \href {https://ui.adsabs.harvard.edu/abs/2024arXiv240616824L} {p. arXiv:2406.16824}

\bibitem[\protect\citeauthoryear{{Leitinger}, {Baumgardt}, {Cabrera-Ziri}, {Hilker}  \& {Pancino}}{{Leitinger} et~al.}{2023}]{Leitinger_2023}
{Leitinger} E.,  {Baumgardt} H.,  {Cabrera-Ziri} I.,  {Hilker} M.,   {Pancino} E.,  2023, \mn@doi [\mnras] {10.1093/mnras/stad093}, \href {https://scixplorer.org/abs/2023MNRAS.520.1456L} {520, 1456}

\bibitem[\protect\citeauthoryear{{Li}, {Wong}, {Hogg}, {Rix}  \& {Chandra}}{{Li} et~al.}{2024}]{li_alpha_bprp}
{Li} J.,  {Wong} K. W.~K.,  {Hogg} D.~W.,  {Rix} H.-W.,   {Chandra} V.,  2024, \mn@doi [\apjs] {10.3847/1538-4365/ad2b4d}, \href {https://ui.adsabs.harvard.edu/abs/2024ApJS..272....2L} {272, 2}

\bibitem[\protect\citeauthoryear{{Malhan} \& {Rix}}{{Malhan} \& {Rix}}{2024}]{Malhan_Rix_2024}
{Malhan} K.,  {Rix} H.-W.,  2024, \mn@doi [\apj] {10.3847/1538-4357/ad1885}, 964, 104

\bibitem[\protect\citeauthoryear{{Martell} \& {Grebel}}{{Martell} \& {Grebel}}{2010}]{Martell_2010}
{Martell} S.~L.,  {Grebel} E.~K.,  2010, \mn@doi [\aap] {10.1051/0004-6361/201014135}, \href {https://ui.adsabs.harvard.edu/abs/2010A&A...519A..14M} {519, A14}

\bibitem[\protect\citeauthoryear{{Martell}, {Smolinski}, {Beers}  \& {Grebel}}{{Martell} et~al.}{2011}]{Martell_2011}
{Martell} S.~L.,  {Smolinski} J.~P.,  {Beers} T.~C.,   {Grebel} E.~K.,  2011, \mn@doi [\aap] {10.1051/0004-6361/201117644}, \href {https://ui.adsabs.harvard.edu/abs/2011A&A...534A.136M} {534, A136}

\bibitem[\protect\citeauthoryear{{Martell} et~al.,}{{Martell} et~al.}{2016}]{Martell_2016}
{Martell} S.~L.,  et~al., 2016, \mn@doi [\apj] {10.3847/0004-637X/825/2/146}, \href {https://ui.adsabs.harvard.edu/abs/2016ApJ...825..146M} {825, 146}

\bibitem[\protect\citeauthoryear{{Mehta} et~al.,}{{Mehta} et~al.}{2025}]{Mehta_2025}
{Mehta} V.~J.,  et~al., 2025, \mn@doi [\mnras] {10.1093/mnras/stae2542}, \href {https://scixplorer.org/abs/2025MNRAS.536.1077M} {536, 1077}

\bibitem[\protect\citeauthoryear{{Merriam-Webster}}{{Merriam-Webster}}{2026}]{MW_detritus}
{Merriam-Webster} 2026, Detritus, \url{https://www.merriam-webster.com/dictionary/detritus}

\bibitem[\protect\citeauthoryear{{M{\'e}sz{\'a}ros} et~al.,}{{M{\'e}sz{\'a}ros} et~al.}{2025}]{Meszaros2025}
{M{\'e}sz{\'a}ros} S.,  et~al., 2025, \mn@doi [\aj] {10.3847/1538-3881/ade4b9}, \href {https://scixplorer.org/abs/2025AJ....170...96M} {170, 96}

\bibitem[\protect\citeauthoryear{{Milone} \& {Marino}}{{Milone} \& {Marino}}{2022}]{milone_multiple_pops_GCs}
{Milone} A.~P.,  {Marino} A.~F.,  2022, \mn@doi [Universe] {10.3390/universe8070359}, \href {https://ui.adsabs.harvard.edu/abs/2022Univ....8..359M} {8, 359}

\bibitem[\protect\citeauthoryear{{Milone} et~al.,}{{Milone} et~al.}{2017}]{Milone_2017}
{Milone} A.~P.,  et~al., 2017, \mn@doi [\mnras] {10.1093/mnras/stw2531}, \href {https://ui.adsabs.harvard.edu/abs/2017MNRAS.464.3636M} {464, 3636}

\bibitem[\protect\citeauthoryear{{Milone} et~al.,}{{Milone} et~al.}{2020}]{Milone_2020}
{Milone} A.~P.,  et~al., 2020, \mn@doi [\mnras] {10.1093/mnras/stz2999}, \href {https://ui.adsabs.harvard.edu/abs/2020MNRAS.491..515M} {491, 515}

\bibitem[\protect\citeauthoryear{{Montegriffo} et~al.,}{{Montegriffo} et~al.}{2023}]{Gaia_bprp_calibration}
{Montegriffo} P.,  et~al., 2023, \mn@doi [\aap] {10.1051/0004-6361/202243880}, \href {https://ui.adsabs.harvard.edu/abs/2023A&A...674A...3M} {674, A3}

\bibitem[\protect\citeauthoryear{{Montegriffo} et~al.,}{{Montegriffo} et~al.}{2026}]{DR4_BPRP_Calibration_Montegriffo_2026}
{Montegriffo} P.,  et~al., 2026, \mn@doi [arXiv e-prints] {10.48550/arXiv.2612.03817}, \href {https://scixplorer.org/abs/2026arXiv261203817M} {p. arXiv:2612.03817}

\bibitem[\protect\citeauthoryear{{Mowla} et~al.,}{{Mowla} et~al.}{2024}]{mowla_firefly_sparkle}
{Mowla} L.,  et~al., 2024, \mn@doi [arXiv e-prints] {10.48550/arXiv.2402.08696}, \href {https://ui.adsabs.harvard.edu/abs/2024arXiv240208696M} {p. arXiv:2402.08696}

\bibitem[\protect\citeauthoryear{{Palau} \& {Miralda-Escud{\'e}}}{{Palau} \& {Miralda-Escud{\'e}}}{2021}]{Palau_2021}
{Palau} C.~G.,  {Miralda-Escud{\'e}} J.,  2021, \mn@doi [\mnras] {10.1093/mnras/stab1024}, \href {https://scixplorer.org/abs/2021MNRAS.504.2727P} {504, 2727}

\bibitem[\protect\citeauthoryear{{Plummer}}{{Plummer}}{1911}]{Plummer_1911}
{Plummer} H.~C.,  1911, \mn@doi [\mnras] {10.1093/mnras/71.5.460}, \href {https://scixplorer.org/abs/1911MNRAS..71..460P} {71, 460}

\bibitem[\protect\citeauthoryear{Price-Whelan}{Price-Whelan}{2017}]{PriceWhelan2017}
Price-Whelan A.~M.,  2017, \mn@doi [Journal of Open Source Software] {10.21105/joss.00388}, 2, 388

\bibitem[\protect\citeauthoryear{{SDSS Collaboration} et~al.,}{{SDSS Collaboration} et~al.}{2026}]{SDSSDR19}
{SDSS Collaboration} et~al., 2026, \mn@doi [\apjs] {10.3847/1538-4365/ae4697}, \href {https://scixplorer.org/abs/2026ApJS..285....9S} {285, 9}

\bibitem[\protect\citeauthoryear{{Savino} \& {Posti}}{{Savino} \& {Posti}}{2019}]{Savino_Posti_2019}
{Savino} A.,  {Posti} L.,  2019, \mn@doi [\aap] {10.1051/0004-6361/201935417}, \href {https://ui.adsabs.harvard.edu/abs/2019A&A...624L...9S} {624, L9}

\bibitem[\protect\citeauthoryear{{Schiavon} et~al.,}{{Schiavon} et~al.}{2017}]{Schiavon_2017}
{Schiavon} R.~P.,  et~al., 2017, \mn@doi [\mnras] {10.1093/mnras/stw2162}, \href {https://ui.adsabs.harvard.edu/abs/2017MNRAS.465..501S} {465, 501}

\bibitem[\protect\citeauthoryear{{Sormani}, {Gerhard}, {Portail}, {Vasiliev}  \& {Clarke}}{{Sormani} et~al.}{2022}]{Sormani_2022}
{Sormani} M.~C.,  {Gerhard} O.,  {Portail} M.,  {Vasiliev} E.,   {Clarke} J.,  2022, \mn@doi [\mnras] {10.1093/mnrasl/slac046}, \href {https://scixplorer.org/abs/2022MNRAS.514L...1S} {514, L1}

\bibitem[\protect\citeauthoryear{{Souza} et~al.,}{{Souza} et~al.}{2024}]{Souza2024_terzan5_runaway}
{Souza} S.~O.,  et~al., 2024, \mn@doi [\apjl] {10.3847/2041-8213/ad91af}, \href {https://ui.adsabs.harvard.edu/abs/2024ApJ...977L..33S} {977, L33}

\bibitem[\protect\citeauthoryear{{Vasiliev} \& {Baumgardt}}{{Vasiliev} \& {Baumgardt}}{2021}]{vasiliev_gc}
{Vasiliev} E.,  {Baumgardt} H.,  2021, \mn@doi [\mnras] {10.1093/mnras/stab1475}, \href {https://ui.adsabs.harvard.edu/abs/2021MNRAS.505.5978V} {505, 5978}

\bibitem[\protect\citeauthoryear{{Woudenberg} \& {Helmi}}{{Woudenberg} \& {Helmi}}{2025}]{Woudenberg_2025_bar}
{Woudenberg} H.~C.,  {Helmi} A.,  2025, \mn@doi [\aap] {10.1051/0004-6361/202555672}, 700, A240

\bibitem[\protect\citeauthoryear{{Xu}, {Tang}, {Li}, {Fern{\'a}ndez-Trincado}, {Zhong}, {Wang}, {Tian}  \& {Huang}}{{Xu} et~al.}{2024}]{Xu2024_method}
{Xu} C.,  {Tang} B.,  {Li} C.,  {Fern{\'a}ndez-Trincado} J.~G.,  {Zhong} J.,  {Wang} L.,  {Tian} H.,   {Huang} Y.,  2024, \mn@doi [\aap] {10.1051/0004-6361/202347797}, \href {https://ui.adsabs.harvard.edu/abs/2024A&A...684A.205X} {684, A205}

\bibitem[\protect\citeauthoryear{{Zhang}, {Belokurov}, {Evans}, {Kane}  \& {Sanders}}{{Zhang} et~al.}{2024}]{Zhang_2024_bar}
{Zhang} H.,  {Belokurov} V.,  {Evans} N.~W.,  {Kane} S.~G.,   {Sanders} J.~L.,  2024, \mn@doi [\mnras] {10.1093/mnras/stae2023}, \href {https://ui.adsabs.harvard.edu/abs/2024MNRAS.533.3395Z} {533, 3395}

\bibitem[\protect\citeauthoryear{{Zhao}, {Zhao}, {Chu}, {Jing}  \& {Deng}}{{Zhao} et~al.}{2012}]{LAMOST}
{Zhao} G.,  {Zhao} Y.-H.,  {Chu} Y.-Q.,  {Jing} Y.-P.,   {Deng} L.-C.,  2012, \mn@doi [Research in Astronomy and Astrophysics] {10.1088/1674-4527/12/7/002}, \href {https://ui.adsabs.harvard.edu/abs/2012RAA....12..723Z} {12, 723}

\bibitem[\protect\citeauthoryear{{de Jong} et~al.,}{{de Jong} et~al.}{2019}]{4most}
{de Jong} R.~S.,  et~al., 2019, \mn@doi [The Messenger] {10.18727/0722-6691/5117}, \href {https://ui.adsabs.harvard.edu/abs/2019Msngr.175....3D} {175, 3}

\makeatother
\end{thebibliography}


\bsp	
\label{lastpage}
\end{document}